\documentclass[aps,prl,reprint,superscriptaddress,floatfix,nofootinbib,colorlinks=true,linkcolor=blue,citecolor=blue,urlcolor=blue]{revtex4-2}
\usepackage{amsmath}
\usepackage{amssymb}
\usepackage{graphicx}
\usepackage{bm}
\usepackage{makecell,orcidlink}
\usepackage{hyperref}
\usepackage{comment}

\newcommand{\dd}{\mathrm{d}}
\newcommand{\phib}{\phi_{b}}
\newcommand{\phic}{\phi_{c}}
\newcommand{\AMH}{AMH$^{-}$}
\newcommand{\AMB}{AMB$^{+}$}

\begin{document}

\title{Vanishing tension selects and chirality twists scalar active networks}

\author{Mintu Karmakar\,\orcidlink{0000-0003-1037-2580}}
\email{mkarmakar094@ucas.ac.cn, mkarmakar094@ub.edu}
\affiliation{Wenzhou Institute of the University of Chinese Academy of Sciences, Wenzhou, Zhejiang 325011, China.}
\affiliation{School of Physical Sciences, University of Chinese Academy of Sciences, Beijing 100049, China.}
\affiliation{Faculty of Mathematics and Physics, University of Ljubljana, 1000 Ljubljana, Slovenia.}
\affiliation{Departament de F\'isica de la Mat\`eria Condensada, Universitat de Barcelona, Mart\'i i Franqu\`es 1, E08028 Barcelona, Spain.}

\begin{abstract}
A scalar theory of active phase separation was found to form filament networks that stop coarsening. We explain when and why. The line tension of a thin strand follows in closed form and is negative only if two active terms act together. Such strands buckle, move and thin until their tension nearly vanishes. This predicts their density without fitted parameters and agrees with networks grown from random states. A chiral current cannot move a strand at linear order, but turns all junctions the same way. Edges become S-shaped with one handedness, and strong chirality tears the network apart.
\end{abstract}

\maketitle

\emph{Introduction.}---Active matter often builds networks of filaments, from contractile actomyosin~\cite{alvarado} to foams of microtubules and motors~\cite{lemma}. Continuum models of such networks have relied on orientational order~\cite{gulati}. Lucas \emph{et al.}~\cite{lucas} have now shown that a conserved scalar field is enough. Their Active Model H$^{-}$ (\AMH) belongs to the family of scalar theories of active phase separation~\cite{wittkowski,tjhung,cates} and forms system-spanning networks whose coarsening stops. In their simulations, isolated filaments bend, move towards their convex side and keep a preferred width. No theory accounts for these observations, or for the region of parameters in which they occur. More generally, it is not known what sets the width of the liquid filaments in active foams~\cite{cates}.

Two pieces of theory are missing. The first is the tension of a filament. In a passive mixture the interfacial tension is positive, filaments shorten, and coarsening never stops~\cite{bray}. In active mixtures, different tensions control the ripening of droplets and the capillary waves of an interface, and each can turn negative~\cite{tjhung,fausti,fausti_erratum}. Both belong to an interface between two bulk phases. A thin filament has no bulk inside, because its two faces are only a few interface widths apart. Negative line tension is known from excitable media, where the filaments about which scroll waves rotate then lengthen and multiply~\cite{biktashev}. An active filament differs in one respect: it carries a conserved mass and must thin as it lengthens. The second missing piece is chirality. The actin cytoskeleton~\cite{naganathan,tee} and fluids of spinning colloids~\cite{soni,massana} break mirror symmetry, and in scalar theories chiral currents along interfaces reshape droplets and domains~\cite{burekovic_chiral,wang,blom}. We know of no study of what such currents do to a network, where every strand has two faces with opposite currents.

Here we supply both pieces for strands, that is, filaments much longer than they are wide. We derive the line tension of a strand in closed form for active coefficients with any dependence on density. It can be negative only when two distinct active terms act together. A strand with negative tension buckles, moves, lengthens and thins until the tension nearly vanishes. This fixes the density and the width of the strands with no free parameter, and networks grown from random initial states approach the predicted density. We then add the chiral partner of the active flux. By symmetry it cannot move a strand at linear order, but it turns every junction in the same sense. Edges become S-shaped with a single handedness, and a stronger chiral flux tears the network into one piece per junction.

\emph{Model.}---The density $\phi(\bm r,t)$ obeys $\partial_t\phi=-\nabla\cdot\bm J$ in two dimensions, with
\begin{equation}
\bm J=-\nabla\mu_\lambda+\zeta(\phi)\,\nabla^2\phi\,\nabla\phi+\chi\,\phi\,\nabla^2\phi\;\bm\epsilon\cdot\nabla\phi ,
\label{eq:model}
\end{equation}
$\mu_\lambda=\phi^3-\phi-K\nabla^2\phi+\lambda|\nabla\phi|^2$ and $\bm\epsilon\cdot\nabla\phi=(\partial_y\phi,-\partial_x\phi)$. The mobility is one. A constant $\zeta(\phi)=\zeta$ gives Active Model B$^{+}$ (\AMB)~\cite{tjhung}, and $\zeta(\phi)=\zeta\phi$ gives \AMH~\cite{lucas}, both with $\chi=0$. The last term is the active flux of \AMH\ turned by a fixed angle. It is the density-weighted form of the chiral flux of Ref.~\cite{burekovic_chiral}. Terms of this form, with a coefficient that depends on density, have been derived for chiral active Brownian particles~\cite{kuroda}. We use $K=2$ as in Ref.~\cite{lucas} and label parameters by $(\lambda,\zeta)$.

\begin{figure*}[t]
\includegraphics[width=\textwidth]{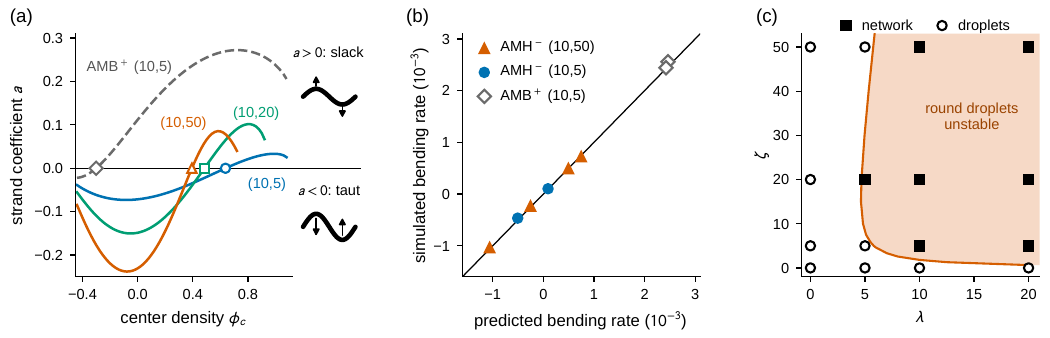}
\caption{Tension of a strand. (a)~Coefficient $a$ of Eq.~\eqref{eq:a} for strands of center density $\phic$ in \AMH\ and \AMB. Open symbols mark vanishing tension. Curves end at the density of the bulk liquid. Slack strands ($a>0$) bend and taut strands ($a<0$) straighten. (b)~Growth rate of a sinuous bend of wavelength 60 for eight strands, from two-dimensional simulations and from the linearized one-dimensional problem. The line is equality. (c)~Shaded: round droplets of radius 20 are linearly unstable to an elliptical shape. Symbols: states reported in Ref.~\cite{lucas}.}
\label{fig:tension}
\end{figure*}

\emph{Tension of a strand.}---A straight strand has center density $\phic$ and coexists with a gas of density $\phib$. We take $w(\phi)=(\partial_x\phi)^2$ as the unknown. The condition of zero flux is then a linear equation for $w$, which we integrate in the End Matter, and $w(\phic)=0$ fixes $\phib$. The solutions form a family labeled by $\phic$, and nothing in one dimension singles out a member of it. We now give the strand a small curvature $\kappa$ and let it move at speed $V$ towards its convex side. Mass conservation requires a flux $V(\phi-\phib)$ across the strand. The curvature correction to $w$ is regular only if $V=a\kappa$ with
\begin{equation}
a=\frac{\displaystyle\int_{\phib}^{\phic}\left(2\lambda\Psi-K\right)\sqrt{w}\;\dd\phi}{\displaystyle\int_{\phib}^{\phic}\Psi\,(\phi-\phib)\,w^{-1/2}\,\dd\phi}\,,
\label{eq:a}
\end{equation}
\begin{equation}
\Psi=E(\phi)\!\int_{\phib}^{\phi}\!\frac{\dd s}{E(s)},\quad
E=\exp\!\int_{\phib}^{\phi}\!\frac{\zeta(s)-2\lambda}{K}\,\dd s .
\label{eq:psi}
\end{equation}
A sinuous bend of wavenumber $q$ grows at a rate $\Gamma(q)$ that follows from a linearized one-dimensional problem and tends to $aq^2$ for long waves. The coefficient $-a$ thus plays the part of a line tension. Strands with $a<0$ are taut and straighten. Strands with $a>0$ are slack: they bend and move towards their convex side [Fig.~\ref{fig:tension}(a)]. Without activity, Eq.~\eqref{eq:a} reduces to $a=-K\!\int(\partial_x\phi)^2\dd x/\!\int(\phi-\phib)^2\dd x$. Two-dimensional simulations of eight strands agree with the predicted rates [Fig.~\ref{fig:tension}(b)].

Three consequences follow. First, both active terms are needed. Bending adds $\zeta\kappa(\partial_x\phi)^2$ to the flux, which for $\zeta>0$ pushes the dense phase towards the convex side. The flanks of the strand adjust, however, and at $\lambda=0$ their adjustment cancels the push exactly for any $\zeta(\phi)$: the numerator of Eq.~\eqref{eq:a} keeps its passive form. Since the denominator is positive, $a>0$ requires $\lambda>0$. It also requires $\zeta(\phi)>0$ somewhere in the strand, because otherwise $2\lambda\Psi\le K$ (End Matter). This is why no networks were seen at $\lambda=0$ or at $\zeta=0$~\cite{lucas}.

Second, the coefficient $\zeta\phi$ of \AMH\ is positive only for $\phi>0$, so its slack strands are dense, $\phic>0$. In \AMB\ at $(10,5)$ strands stay slack down to $\phic=-0.30$, not far above the gas density of $-0.66$. They move as well, and at $\phic=1$ their coefficient $a$ is seven times that of \AMH, but they thin away. In a simulation the crest density of such a strand falls from 1 to about 0.1 by $t=3000$, while it stays near 1 in \AMH. Motion is therefore not special to \AMH; strands that stay dense are.

Third, for constant $\zeta$ the numerator of Eq.~\eqref{eq:a} is, up to a positive factor, minus the Ostwald tension of a vapor bubble~\cite{tjhung,cates}, evaluated on the profile of the strand. Dense strands bend for the signs of activity that reverse the ripening of bubbles but not of droplets.

\emph{Onset of networks.}---Networks can form when droplets elongate, an instability known from wet scalar active matter~\cite{singh}. We computed the growth rate of an elliptical deformation of a droplet of radius 20 from the linearized equation (End Matter). Its sign reproduces all 16 states of the published phase diagram [Fig.~\ref{fig:tension}(c)], including the reentrance at $\lambda=5$, where droplets are unstable only for $8\lesssim\zeta\lesssim31$. At $\lambda=10$ we predict the onset at $\zeta\simeq1.8$, inside the published interval from 1.5 to 3. At $\zeta=50$ we predict $\lambda\simeq5.8$, whereas networks were reported between 5 and 5.5~\cite{lucas}. The difference comes from the grid. Our simulated droplets start to elongate between $\lambda=5$ and 5.5 at the published grid spacing of 1, and between 5.5 and 6 at half that spacing. A random state at $(5.5,50)$ likewise forms a network at spacing 1 but, up to $t=2\times10^5$, not at half that spacing.

\begin{figure*}[t]
\includegraphics[width=\textwidth]{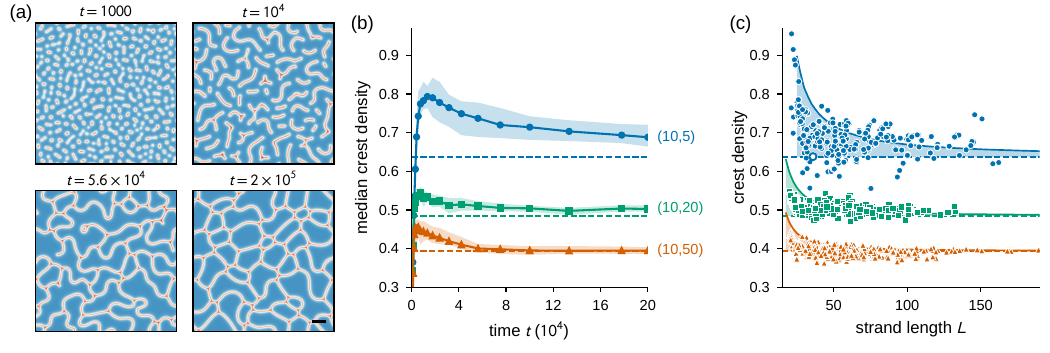}
\caption{Selection of the strand density. (a)~Network grown from a random state in \AMH\ at $(10,50)$. Blue, dilute; red, dense. Scale bar: 40. (b)~Median crest density of the strands longer than 20 at three points $(\lambda,\zeta)$, with quartiles (shaded), averaged over three runs. Dashed: density at which the tension vanishes, Eq.~\eqref{eq:a} with $a=0$. (c)~Crest density of each strand at $t=2\times10^5$ against its length $L$. Filled symbols, edges between two junctions; open symbol, the one strand with a free end. Shaded: window in which an edge is at rest, from vanishing tension (dashed) to the density at which a bend of wavelength $2L$ stops growing (solid). No parameter is fitted.}
\label{fig:select}
\end{figure*}

\emph{Selection of the strand density.}---At fixed mass, a slack strand that buckles becomes longer and thinner. This lowers $\phic$ and, except in the densest strands, also $a$. In a network the ends of an edge are held by junctions but can turn, so an edge of length $L$ admits bends of wavelength up to about $2L$. It stops buckling where the longest of them no longer grows, $\Gamma(\pi/L)=0$, at a density slightly above that of vanishing tension. Below the density of vanishing tension the edge is taut, and a network of taut strands coarsens like a passive one, which thickens its strands. An edge is therefore at rest in a narrow window of densities that starts at $a(\phic)=0$. For long edges the window closes: an arrested network consists of strands whose tension vanishes. The mean composition then sets the size of the mesh but not the density of the strands. Stripe patterns offer an equilibrium analogy, since symmetric grain boundaries select stripes that are marginally stable against zigzag bending~\cite{lloyd}.

Figure~\ref{fig:select} tests this selection in networks grown from random states at the published mean density of $-0.4$~\cite{lucas}, with three runs at each of three points $(\lambda,\zeta)$ (End Matter). Droplets form, elongate, move and merge into a connected network [Fig.~\ref{fig:select}(a)]. The crest density of the strands overshoots and then falls towards the density of vanishing tension [Fig.~\ref{fig:select}(b)]. At the end of the runs the median lies inside the predicted window at all three points (Table~\ref{tab:density}). It exceeds the density of vanishing tension by less than 1\% at $(10,50)$, by 4\% at $(10,20)$ and by 8\% at $(10,5)$, where it is still falling. For edges longer than 100 the excess is smaller still [Fig.~\ref{fig:select}(c)]. Short edges buckle only at higher densities, and their densities scatter upwards. By then coarsening has stopped. In the network of Fig.~\ref{fig:select}(a) the number of junctions no longer falls but rises, from 51 at $t=5.6\times10^4$ to 76 at $t=2\times10^5$, because strands lengthen and connect.

We ran the other four network points of Ref.~\cite{lucas} in the same way. There too the median ends inside the window, 2\% to 11\% above the density of vanishing tension. At $(20,5)$ the median comes from below: the first strands are taut, and it rises from 0.40 at $t=1.8\times10^4$ to 0.56, close to the top of the window. The mean composition also acts as predicted. Raising it at $(10,50)$ from $-0.5$, where the strands have not yet joined into one network, to $-0.3$ raises the number of junctions from 14 to 208, while the median strand density stays between 0.395 and 0.401. A direct test starts from a ready-made honeycomb with edges of length 40 and a density of 0.51, above the window. Its edges buckle near $t=10^4$. From $t=2\times10^4$ to $6\times10^4$ the median density stays between 0.399 and 0.407, inside the window of 0.394 to 0.409. The published data agree as well. At $(10,50)$ the published mean width is about 5.9~\cite{lucas}; we predict 5.7 at vanishing tension and measure the same in our networks. At $(10,5)$ the published density along network edges, relative to gas and junctions, falls to about 0.77; we predict 0.75 and measure 0.78.

\begin{table}[b]
\caption{Crest density of the strands with lengths from 20 to 190 at $t=2\times10^5$. Window: from vanishing tension to the density at which a bend of wavelength $2L$ stops growing, for the median length $L$. Observed: median and quartiles over the $n$ strands of three runs.}
\label{tab:density}
\begin{ruledtabular}
\begin{tabular}{lccrr}
$(\lambda,\zeta)$ & window & observed & $L$ & $n$ \\ \hline
(10,5) & 0.637--0.715 & 0.689 [0.664, 0.722] & 51 & 312 \\
(10,20) & 0.484--0.510 & 0.503 [0.496, 0.512] & 45 & 411 \\
(10,50) & 0.394--0.404 & 0.395 [0.387, 0.404] & 55 & 306
\end{tabular}
\end{ruledtabular}
\end{table}

\emph{Chirality.}---The chiral flux in Eq.~\eqref{eq:model} runs along the contours of $\phi$. Its divergence vanishes wherever $\nabla^2\phi$ is constant along a contour, hence for straight strands and round droplets, as noted for chiral Active Model B~\cite{burekovic_chiral}. For a bent strand we can say more. Reflection about the axis of the strand changes the sign of $V$, of $\kappa$ and of $\chi$. A term in $V$ that is linear in the bend and in $\chi$ would be even under this reflection, so it cannot occur. A single interface lacks the symmetry, and there the same flux makes capillary waves travel~\cite{burekovic_chiral}. The two faces of a strand carry opposite currents whose effects cancel. They do not cancel at a free end or at a junction. The contours in the corner between two arms are curved, so the flux changes along them and moves matter from one side of the corner to the other. The three corners of a junction do this in the same sense, and the junction turns.

\begin{figure*}[t]
\includegraphics[width=\textwidth]{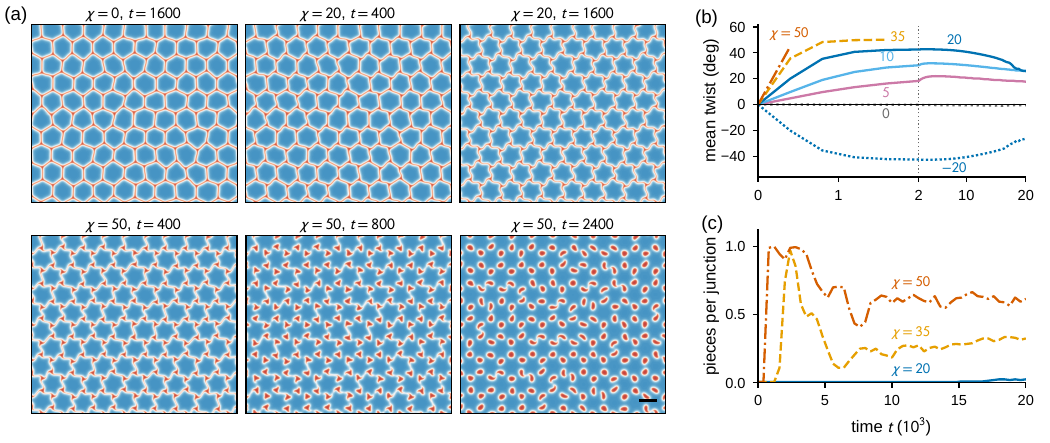}
\caption{Chirality twists and tears a network. (a)~Networks at $(10,50)$, started from the same irregular honeycomb of straight strands, without and with the chiral flux. Colors as in Fig.~\ref{fig:select}. Scale bar: 50. (b)~Mean twist of the edges, counted positive clockwise, for $\chi=35$ and 50 until the network tears. The time axis changes scale at the dotted line. (c)~Number of separate dense pieces divided by the number of junctions at the start.}
\label{fig:chiral}
\end{figure*}

Figure~\ref{fig:chiral} shows what follows for a network of 200 junctions and 300 edges. We define the twist of an edge as the mean angle between its two end tangents and the straight line that joins its junctions. It vanishes for a symmetric arc, and its sign gives the handedness of an S shape. Without chirality the mean twist stays zero within error. With it, all junctions turn in the same sense, and at $\chi=20$ all 300 edges have the same handedness at $t=400$ and 1600 [Fig.~\ref{fig:chiral}(a)]. The mean twist first grows at a rate proportional to $\chi$, and reversing $\chi$ reverses it [Fig.~\ref{fig:chiral}(b)]. At $\chi=20$ it reaches $43^\circ$ by $t=2000$ and is still $41^\circ$ at $t=10^4$. The junctions meanwhile stretch the edges to a density of about 0.34, below that of vanishing tension, so that taut edges balance the torque. The edges go on thinning, and at $t\simeq1.5\times10^4$ the first of them break. At $\chi=30$ this happens at $t\simeq4000$ and at $\chi=35$ at 1600. There, and at $\chi=50$, the twist reaches $45^\circ$ to $50^\circ$ and the edges are drawn out until they snap. At $\chi=50$ all of them do so between $t=400$ and 1200, and the network falls into 200 pieces, one for each junction [Fig.~\ref{fig:chiral}(c)]. The pieces round up, stretch again, because droplets are unstable at these parameters, and reconnect. At $\chi=35$ their number falls from 194 at $t=2400$ to 22 at $t=6000$ and then climbs to about 65. At $\chi=50$ it fluctuates between 110 and 133 from $t=10^4$ on. The network thus keeps breaking and re-forming. No noise is needed, unlike for the break-and-reform dynamics of Ref.~\cite{lucas}.

Two more honeycombs with other random displacements behave alike, and so do the networks grown from random states at $(10,50)$ when $\chi$ is switched on at the end of their runs. At $\chi=20$ about 95\% of their edges have the same handedness after a time of 2000, and the networks are still connected after $2\times10^4$. At $\chi=50$ they fall into about one piece per junction.

\emph{Discussion.}---Scalar active networks consist of strands whose line tension nearly vanishes. This rule replaces the balance of tensions that shapes passive foams. It follows from Eq.~\eqref{eq:a}, which extends to any density dependence of $K$, $\lambda$, $\zeta$ and the mobility (End Matter), and thus covers the coefficient functions that have been derived from particle models~\cite{burekovic,kuroda}. For such a model it tells without a simulation whether networks can arrest, and at which strand density. The same formula could be tested on the filament phase found in a theory of chemically active emulsions~\cite{ilker}. Odd surface flows do not affect the stationary properties of an interface~\cite{langford}, but they can break up elongated droplets~\cite{burekovic_chiral}. In a network they act at every junction and give the edges a handedness.

Two predictions could be checked in experiments. Diluting a network should enlarge its mesh and leave the density of its strands unchanged. In a chiral material the edges should be S-shaped with one handedness. The actin cytoskeleton and colloidal spinners, whose chirality has a consistent sign~\cite{naganathan,tee,soni,massana}, are candidates. We know of no measurement of the handedness of network edges.

Our results have limits. They hold in two dimensions and without noise. Chirality was studied at one point $(\lambda,\zeta)$ only. \AMH\ was motivated as an overdamped limit of Active Model H~\cite{tiribocchi}, but it omits the pressure that keeps the flow incompressible. With the pressure restored, dense strands bend even at $\lambda=0$ (End Matter), so the conditions derived here apply to dry systems. A theory of the torque at a junction is still missing.

\begin{acknowledgments}
\end{acknowledgments}

\emph{Data availability.}---The simulation and analysis code, the parameters of every run, the quantities measured in every saved frame and the data shown in the figures are openly available~\cite{data}.

\emph{AI Use Disclosure.}---Claude Opus 5.6 (Anthropic), used through the Claude app, to assist in writing plotting scripts and developing simulation scripts. We independently verified
its output and take full responsibility for the content of this manuscript.

\bibliography{refs}

\appendix
\section*{End Matter}

\emph{Appendix A: Derivation of Eq.~\eqref{eq:a}.}---Let $x$ be the coordinate normal to the strand and primes denote $\dd/\dd\phi$. With $\partial_x^2\phi=w'/2$, dividing $J_x=0$ by $\partial_x\phi$ gives
\begin{equation}
\tfrac{K}{2}\,w''-\left[\lambda-\tfrac12\zeta(\phi)\right]w'=f''(\phi),
\label{eq:w}
\end{equation}
where $f''=3\phi^2-1$ and $w(\phib)=w'(\phib)=0$. The factor $E$ of Eq.~\eqref{eq:psi} turns this into $(Ew')'=2Ef''/K$, so that
\begin{equation}
w'(\phi)=\frac{2}{K\,E(\phi)}\int_{\phib}^{\phi}E(s)f''(s)\,\dd s .
\label{eq:wsol}
\end{equation}
A second integration and $w(\phic)=0$ fix $\phib$. Strands exist up to the density of the bulk liquid, where their width diverges.

Now bend the strand, with $x$ pointing to the convex side. Then $\nabla^2\phi=\partial_x^2\phi+\kappa\,\partial_x\phi$ and $J_x=V(\phi-\phib)$ to first order in $\kappa$. The flux that leaves the strand for the gas is smaller by one power of $q$ and makes the first correction to $\Gamma=aq^2$ of order $|q|^3$. On the two flanks $\partial_x\phi=\sigma\sqrt w$, with $\sigma=+1$ on the concave and $-1$ on the convex side. With $w\to w+\sigma\kappa w_1$ and $V=a\kappa$,
\begin{equation}
(E\,w_1')'=\frac{2E}{K}\left[a\,\frac{\phi-\phib}{\sqrt w}-K(\sqrt w)'-\zeta\sqrt w\,\right].
\label{eq:w1}
\end{equation}
The flanks share one maximum and one second derivative there, so $w_1(\phic)=w_1'(\phic)=0$. At the gas, $w_1(\phib)=0$, while $w_1'(\phib)$ is free because the gas densities on the two sides may differ. Integrating Eq.~\eqref{eq:w1} twice and exchanging the order of integration gives $\int_{\phib}^{\phic}\Psi\,[\dots]\,\dd\phi=0$, with the bracket of Eq.~\eqref{eq:w1}. One integration by parts and $K\Psi'=K-(2\lambda-\zeta)\Psi$ then yield Eq.~\eqref{eq:a}.

\emph{Appendix B: Sign of the tension.}---Let $\lambda>0$ and $\zeta(\phi)\le0$ in the strand. $\Psi$ starts from zero, and wherever $\Psi=K/2\lambda$ its slope is $\Psi'=\zeta/2\lambda\le0$. It cannot cross this value from below, hence $2\lambda\Psi\le K$ and $a\le0$. For constant $\zeta$, the function $\psi$ of Refs.~\cite{tjhung,cates} satisfies $\psi'=E$ up to a factor, so that $\Psi=\psi-\psi(\phib)$ and $K-2\lambda\Psi=K\psi'-\zeta[\psi-\psi(\phib)]$. This is the integrand of the Ostwald tension of a vapor bubble.

\emph{Appendix C: General coefficients.}---Let
\begin{multline}
\bm J=-M(\phi)\big\{\nabla\big[g(\phi)-K(\phi)\nabla^2\phi+\lambda(\phi)|\nabla\phi|^2\big]\\
-\zeta(\phi)\nabla^2\phi\,\nabla\phi-\nu(\phi)|\nabla\phi|^2\nabla\phi\big\}.
\label{eq:general}
\end{multline}
The same steps give
\begin{equation}
a=\frac{\int_{\phib}^{\phic}(\zeta u-Ku')\sqrt w\,\dd\phi}{\int_{\phib}^{\phic}u\,(\phi-\phib)\,(M\sqrt w)^{-1}\dd\phi},
\label{eq:ageneral}
\end{equation}
where $u$ solves $(Ku')'+2\lambda u'-(\zeta u)'+2\nu u=0$ with $u(\phib)=0$ and $u'(\phib)=1$. For constant $K$ and $\lambda$, $\nu=0$ and $M=1$ one recovers $u=\Psi$. For four sets of polynomial coefficients, Eq.~\eqref{eq:ageneral} agrees with the growth rate of long bends obtained from the linearized equation on a grid.

\emph{Appendix D: Droplets.}---We solve the radial equation for a steady droplet of radius 20 in a gas, linearize Eq.~\eqref{eq:model} about it for perturbations proportional to $\cos2\theta$, and take the largest eigenvalue. The boundary in Fig.~\ref{fig:tension}(c) was computed with a radial spacing of 0.1. The simulated droplets near $\zeta=50$ start with a radius of 20 and an elliptical deformation of 10\%.

\emph{Appendix E: Simulations.}---We use explicit Euler steps and nine-point isotropic stencils in a periodic box, as in Ref.~\cite{lucas}, with grid spacing 0.5 and time step 0.002 unless stated otherwise. Networks from random states start from the mean density plus uniform noise of amplitude 0.05 and run to $t=2\times10^5$ in a box of side 512, three times at each point with different random numbers, and once for the onset at $\zeta=50$. The grid shifts the density of vanishing tension by less than 0.01 at the points of Fig.~\ref{fig:select}. At $\lambda=20$, where interfaces are steeper, it also pins strands that run parallel to it against small bends. The comparison of thinning strands in \AMB\ and \AMH\ and the ready-made honeycomb without chirality (32 junctions) use a spacing of 0.8 and a time step of 0.012. To measure a network we take the points denser than the mean of the largest and the smallest density, as in Ref.~\cite{lucas}, thin this region to lines, and cut the density across each line. Crest density and width are medians over the middle third of a line. The predicted width and relative density in the comparison with Ref.~\cite{lucas} use the largest and the smallest density of our own networks. The chiral runs start from a honeycomb with edges of length 40 whose junctions are displaced at random by up to 4 along each axis. The strands have 1.2 times the mass per length of the strand with $a=0$.

\emph{Appendix F: Relation to Active Model H.}---In Active Model H the density is carried by an incompressible flow~\cite{tiribocchi}. Reference~\cite{lucas} takes the velocity proportional to the divergence of the interfacial stress and leaves out the pressure. The difference matters. The active flux of \AMH\ is $\phi$ times the velocity $\zeta\nabla^2\phi\nabla\phi$. If this velocity is replaced by its divergence-free part, dense strands bend even at $\lambda=0$. For $\zeta=5$, $\phic=0.95$ and a wavelength of 30, linear theory gives a growth rate of $1.58\times10^{-3}$ and a pseudospectral simulation gives $1.56\times10^{-3}$. Without the pressure, strands straighten at $\lambda=0$. The sign of the active flux in Eq.~\eqref{eq:model} is that of Eq.~(4) of Ref.~\cite{lucas}, which is opposite to the one implied by the stress in its Eq.~(2). We therefore read $\zeta(\phi)$ as a coefficient allowed by symmetry in a dry system.

\end{document}